\documentclass[runningheads]{llncs}

\usepackage[T1]{fontenc}
\usepackage{lmodern}
\usepackage{graphicx,verbatim}
\usepackage{amsmath}
\usepackage{microtype}
\usepackage{url}
\usepackage{booktabs}
\usepackage{multirow}
\usepackage{todonotes}

\usepackage{tabularx}
\usepackage{bm}
\begin{document}
\title{Uncertainty-Aware Bone Age Assessment: Analysis of Conformal and Bayesian Methods}

\titlerunning{Uncertainty-Aware Bone Age Assessment}

\author{Nadide Bilge Doğan$^{\star}$ \and
Fuat Işıklan$^{\star}$ \and
Mümin Emir Soydal$^{\star \dagger}$ \and
Tufan Kumbasar \and
Ilkay Oksuz \and
Hazım Kemal Ekenel \and
Behçet Uğur Töreyin}

\authorrunning{N. B. Doğan et al.}

\institute{Istanbul Technical University, Istanbul, Turkey \\
\email{\{dogann19,isiklanfuat,soydal25,kumbasart,oksuzilkay,ekenel,toreyin\}@itu.edu.tr}\\[1mm]
$^{\star}$Equal Contribution    $^{\dagger}$Corresponding Author}

\maketitle%
{\let\thefootnote\relax\footnotetext{This is a preprint of the following work: N.~B. Doğan, F.~Işıklan, M.~E. Soydal, T.~Kumbasar, I.~Oksuz, H.~K. Ekenel, B.~U. Töreyin, \emph{Uncertainty-Aware Bone Age Assessment: Analysis of Conformal and Bayesian Methods}, UNSURE 2026 (MICCAI 2026 Workshop), Springer, 2026.}}
\begin{abstract}
Bone age assessment from pediatric hand radiographs is widely used to evaluate skeletal maturity; yet, most deep learning methods provide only point estimates without indicating their reliability. This limitation is critical in clinical and forensic settings, where incorrect but overconfident estimates can affect downstream decisions. In this work, we present a unified benchmark of uncertainty quantification methods for bone age regression on the RSNA Pediatric Bone Age dataset. We train multi-input models that combine hand radiographs with sex information and evaluate three backbones: EfficientNet-B3, ConvNeXtV2-Tiny, and ViT-B/16, allowing us to assess whether UQ performance is model-agnostic. We compare six uncertainty quantification strategies: vanilla conformal prediction (CP), kNN-based CP (kNN-CP), Random-Forest-based CP (RF-CP), conformalized quantile regression, Monte Carlo Dropout (MCD), and Bayesian Neural Networks (BNNs). Methods are benchmarked through quantitative evaluations of point prediction accuracy and uncertainty quantification metrics across multiple nominal coverage levels, together with a qualitative analysis of the resulting prediction intervals.
EfficientNet-B3 achieves the highest prediction accuracy, while RF-CP consistently provides the best coverage--width trade-off by producing adaptive prediction intervals with reliable empirical coverage. Vanilla CP and kNN-CP remain competitive, whereas MCD tends to under-cover, and BNNs produce overly conservative intervals.
The source code is available at \url{https://github.com/bilgedogan/boneage_uncertainty}.


\end{abstract}
\section{Introduction}\label{sec:intro}
Skeletal bone age assessment from hand radiographs is a fundamental task in medical imaging. Unlike chronological age, bone age reflects skeletal maturity. Pediatricians use bone age assessment to diagnose growth disorders, evaluate endocrine abnormalities, and monitor responses to growth hormone therapy~\cite{prokop2021}. Forensically, it plays a vital legal role in estimating chronological age when official records are missing or unreliable~\cite{diagnostics15030257}. Both clinical and forensic use cases demand highly reliable bone age estimation frameworks.

Conventionally, bone age is estimated manually via the Greulich-Pyle atlas or Tanner-Whitehouse scoring~\cite{zhang2026}, processes restricted by subjectivity and time constraints.
To overcome these, deep learning approaches initially deployed convolutional neural networks (CNNs) for automated skeletal feature extraction~\cite{pediatric2018}. Advanced iterations incorporated attention mechanisms to focus on diagnostically critical bone regions~\cite{yang2023multi}. Recently, multimodal transformer-based architectures~\cite{zhang2024bae} have emerged, jointly modeling radiographs and patient metadata within a unified network to maximize estimation accuracy.

Despite these advancements, point predictions alone are insufficient for clinical and forensic deployment because they provide no measure of prediction reliability. Uncertainty quantification (UQ) through Prediction Intervals (PIs) is therefore essential to identify uncertain predictions and mitigate the risks of overconfident errors in decision-making \cite{Abdar}.
Existing UQ paradigms address this challenge through different formulations. Bayesian Neural Networks (BNNs) learn distributions over model weights to estimate predictive uncertainty~\cite{blundell2015weight}, while Monte Carlo Dropout (MCD) approximates Bayesian inference through stochastic dropout at test time~\cite{gal2016dropout}. In contrast, Conformal Prediction (CP)~\cite{papadopoulos2002inductive,vovk2005algorithmic} provides a distribution-free framework, producing prediction intervals (PIs) with finite-sample coverage guarantees under the exchangeability assumption. Vanilla CP calibrates the absolute residuals using a single global threshold; therefore, it generates constant-width PIs. To obtain adaptive PIs, CP variants such as k-Nearest Neighbor-based CP (kNN-CP) and Random Forest-based CP (RF-CP) introduce sample-dependent residual scaling~\cite{papadopoulos2008normalized,papadopoulos2011regression,johansson2014regression,bostrom2017accelerating}. Conformalized Quantile Regression (CQR) extends CP by conformally calibrating conditional quantile estimates to guarantee finite-sample coverage~\cite{romano2019conformalized}, \cite{11360752}.

A systematic comparison of UQ methods has proven valuable across various fields. For example, BNNs, MCD, and ensemble methods have been compared for lifespan prognostics~\cite{basora2025benchmark}, while CP and quantile methods have been evaluated for physiological signals~\cite{bench2026systematic}. Closest to our work, CP was benchmarked across multiple CNNs for chronological age estimation from panoramic radiographs~\cite{upalananda2026conformalized}.

In this work, we present a benchmark of UQ methods for bone age assessment. We first develop multimodal point prediction models that combine hand radiographs with patients' gender, using three backbone architectures: EfficientNet-B3~\cite{sutha2025efficientnet}, ConvNeXtV2-Tiny~\cite{bram2025skeletal}, and ViT-B/16. These cover complementary design families, such as an efficient CNN, a modern convolutional architecture, and a vision transformer, letting us test whether the UQ methods remain model-agnostic rather than tied to a single feature extractor.
Building upon these predictors, we systematically evaluate a diverse set of UQ methods, including BNNs, MCD, Vanilla-CP, kNN-CP, RF-CP, and CQR. We evaluate both predictive and UQ performance, providing an assessment of the strengths and limitations of these approaches for clinically relevant bone age estimation.

The remainder of this paper is organized as follows. Section II describes the proposed methodology, including the prediction models and the UQ methods. Section III presents the quantitative and qualitative comparative results. Finally, Section IV concludes the paper and discusses the main findings.

\section{Methodology} \label{sec:methodology}

This section presents the benchmark framework used to evaluate UQ methods for pediatric bone age estimation. We first describe the multimodal point prediction models based on three deep learning backbones, followed by six UQ methods.

\subsection{Bone Age Estimation Model Structure}

\begin{figure}
\includegraphics[width=\textwidth]{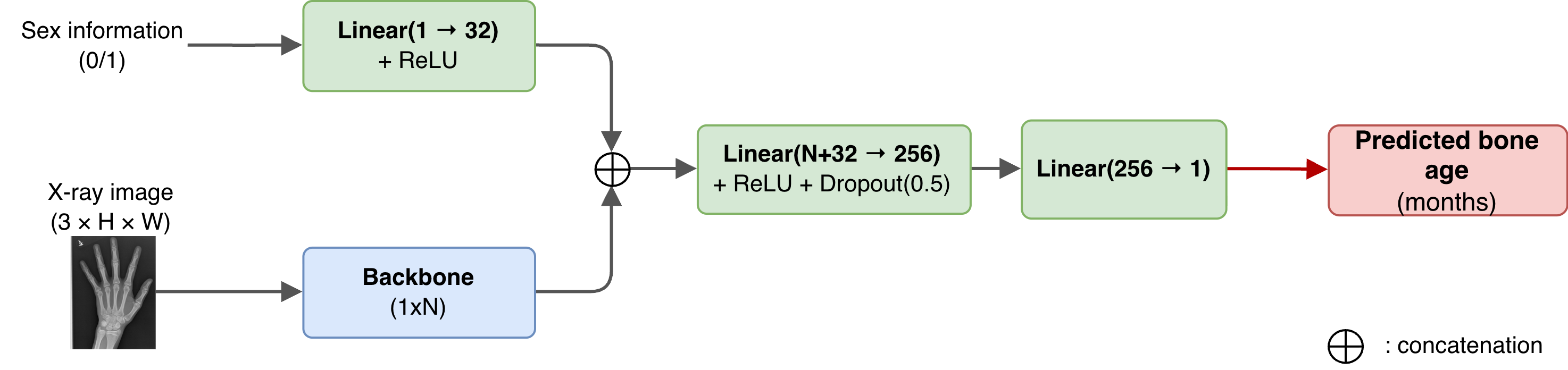}
\caption{Multi-input regression model. Image features ($N$-d) are concatenated with a $32$-d sex embedding and regressed to bone age through two fully connected layers.} \label{fig:regression}
\end{figure}

We implement a multi-input regression model $f(x_i)$, as shown in Figure~\ref{fig:regression}, where $x_i$ consists of the hand radiograph and the corresponding binary gender information for sample $i$, and $y_i$ denotes the ground-truth bone age. Image features are extracted using an ImageNet-pretrained backbone, while the gender information is projected to a $32$-dimensional embedding through a fully connected layer. The backbone output and sex embedding are concatenated to obtain the joint representation $z_i$, which is then used to predict the normalized bone age $\hat{y}_i=f(x_i)$. Consistent with prior multimodal bone age estimation models~\cite{zhang2024bae,kim2024assessment}, our models jointly process hand radiographs and patient sex.

Each backbone is initialized with pretrained weights and trained end-to-end on our task. During training, all images are resized to $M\times M$, and are normalized with the ImageNet mean and standard deviation. Data augmentation techniques are also applied during training, including random rotations, horizontal flipping, affine transformations, and brightness and contrast jittering.

\subsection{Benchmarked Uncertainty Quantification Methods}

The benchmark comprises three categories of UQ methods. The first includes Bayesian approaches, namely BNNs and MCD, which estimate uncertainty directly from the predictive model. The second comprises post-hoc CP methods, which construct PIs by calibrating pretrained point prediction models. The third is CQR, which first learns conditional quantiles and subsequently applies conformal calibration. To ensure a fair comparison, all methods are evaluated using identical data splits, backbone architectures, and nominal coverage levels.

\noindent\textbf{Conformal prediction--} CP constructs PIs $\Gamma_{\delta}(\cdot)$ by calibrating a pretrained point predictor on the held-out calibration set $\mathcal{D}_{\mathrm{cal}}=\{(x_i,y_i)\}_{i=1}^{n_{\mathrm{cal}}}$. For a target coverage level $\delta$, calibration residuals $(r_i)$ are used as nonconformity scores to estimate a finite-sample corrected quantile, which defines the PI $\Gamma_{\delta}(\cdot)$ \cite{papadopoulos2002inductive}. In this study, we handle the standard vanilla CP, and two normalized variants.

\textbf{Vanilla CP --}
Standard vanilla CP is used as the non-adaptive conformal
baseline~\cite{lei2018distribution}. Given a  $f(x_i)$ and
$\mathcal{D}_{\mathrm{cal}}$, we computed $\Gamma_{\delta}(x)$ as
\begin{equation}
\begin{gathered}
r_i = |y_i-f(x_i)| ,
 \\[2pt]
\Gamma_{\delta}(x)
=
\left[
f(x)-q_{\delta}(r),
f(x)+q_{\delta}(r)
\right].
\end{gathered}
\label{eq:vanilla_cp}
\end{equation}
where $q_{\delta}(.)$ is the finite-sample corrected empirical $\delta$-quantile and is computed from the sorted calibration residuals. Note that all PIs share a constant width, as $q_{\delta}$ reflects the overall error distribution.

\textbf{kNN-CP --} Unlike Vanilla CP, kNN-CP employs a sample-dependent difficulty estimate, $\sigma(\cdot)$, to normalize $(r_i)$ before  calibration~\cite{papadopoulos2011regression}:

\begin{equation}
\tilde{r}_i =
\frac{|y_i-{f}(x_i)|}{{\sigma}(z_i)+\epsilon}
\label{eq:ncp_score}
\end{equation}
where $\epsilon$ is a small constant for numerical
stability. In the kNN variant, ${\sigma}(z)$ is computed as the mean absolute residual among the $k$ nearest calibration samples in the embedding space. For a test sample, the calibrated normalized threshold $q_{\delta}$ is then
rescaled by its estimated difficulty,
\begin{equation}
\begin{gathered}
\Gamma_{\delta}(x)
=
\left[
f(x)-q_{\delta}\left({\sigma}(z)+\epsilon\right),
f(x)+q_{\delta}\left({\sigma}(z)+\epsilon\right)
\right].
\label{eq:ncp_interval}
\end{gathered}
\end{equation}
This produces locally adaptive PIs that become wider in regions with larger calibration residuals.

\textbf{RF-CP --}
The RF  variant uses the same normalized conformal formulation in
Eqs.~\eqref{eq:ncp_score}--\eqref{eq:ncp_interval}, but replaces the kNN
difficulty estimate with a bootstrap random-forest estimator. The RF is trained on the calibration set. Out-of-bag variability is used as the sample-dependent difficulty estimate ${\sigma}(z)$, following RF-CP approaches~\cite{bostrom2017accelerating,johansson2014regression}. This keeps the point predictor unchanged while allowing the final interval width to vary across test samples.

\noindent\textbf{Conformalized quantile regression--}
CQR constructs adaptive PIs by combining quantile regression with conformal calibration~\cite{romano2019conformalized}. Thus, CQR requires separate quantile training. For each target coverage level $\delta$, the scalar regression head is replaced with a two-output quantile head predicting the lower and upper conditional quantiles
$\hat{q}_{i,\ell}=\hat{q}_{(1-\delta)/2}(x_i)$ and
$\hat{q}_{i,u}=\hat{q}_{\delta/2}(x_i)$. The model is trained using the
pinball loss~\cite{koenker1978regression}, augmented with a quantile crossing penalty:
\begin{equation}
\mathcal{L}_{\mathrm{CQR}}
=
\frac{1}{B}\sum_{i=1}^{B}
\left[
\rho_{(1-\delta)/2}(y_i-\hat{q}_{i,\ell})
+
\rho_{\delta/2}(y_i-\hat{q}_{i,u})
+
\lambda_{\mathrm{cross}}
\left[\hat{q}_{i,\ell}-\hat{q}_{i,u}\right]_{+}
\right]
\label{eq:cqr_loss}
\end{equation}
where $B$ is the batch size, $\rho_{\tau}(u)=\max(\tau u,(\tau-1)u)$ is the
pinball loss, $[.]_{+}=\max(0,.)$, and $\lambda_{\mathrm{cross}}=10$.
The preliminary quantile
intervals are then calibrated on the $\mathcal{D}_{\mathrm{cal}}$ using the CQR nonconformity score~\cite{romano2019conformalized},
as implemented in TorchCP~\cite{huang2025torchcp}:
\begin{equation}
r_i^{\mathrm{CQR}}
=
\max
\left\{
\hat{q}_{i,\ell}-y_i,\;
y_i-\hat{q}_{i,u}
\right\}.
\label{eq:cqr_score}
\end{equation}
In this study, the point prediction is calculated as $\hat{y}_i = \left(\hat{q}_{i,\ell} + \hat{q}_{i,u}\right) / 2.
$

\noindent\textbf{Monte Carlo Dropout --}
By leaving the dropout layer active during inference, repeated stochastic
forward passes approximate samples from the posterior over the network's
weights~\cite{gal2016dropout}. We run $T=60$ stochastic forward passes per
test input $x$, each yielding a prediction
$ \hat{y}_t = f(x;w_t), \quad t=1,\ldots,T,$  \label{eq:mcd_forward}
where $w_t$ denotes the network weights realized under the $t$-th
independently sampled dropout mask. The predictive mean and standard
deviation are then given by
\begin{equation}
\mu(x) = \frac{1}{T}\sum_{t=1}^{T}\hat{y}_t,
\qquad
\sigma(x) = \sqrt{\frac{1}{T}\sum_{t=1}^{T}\left(\hat{y}_t-\mu(x)\right)^2}.
\label{eq:mcdbnn_meanstd}
\end{equation}
Assuming approximate normality of the predictive distribution, the PI is constructed as
\begin{equation}
\Gamma_{\delta}(x)
=
\left[
\mu(x) - z_{\delta}\,\sigma(x),\;\;
\mu(x) + z_{\delta}\,\sigma(x)
\right]
\label{eq:mcd_interval}
\end{equation}
where $z_{\delta}$ is the two-sided standard normal critical value for the desired
coverage $\delta$ (e.g., $z_{\delta} = 1.96$ for $\delta = 0.95$), obtained from the standard normal quantile table.
\noindent\textbf{Bayesian Neural Networks --}
BNN is implemented via Bayes by Backprop~\cite{blundell2015weight,krishnan2022bayesiantorch}, which
approximates the posterior over weights with a fully factorized Gaussian
$q_{\theta}(w)=\mathcal{N}(w;\mu_{\theta},\sigma_{\theta}^2)$ trained via the
reparameterization trick. Only the regression head is replaced with
variational layers, while the pretrained backbone remains deterministic. At
each of $T=50$ stochastic forward passes, weights are sampled as
$w_t \sim q_{\theta}(w)$ and propagated through the radiograph and sex
inputs to obtain
$\hat{y}_t = f(x;w_t), \quad t=1,\ldots,T.$
\label{eq:bnn_forward}
As with MC Dropout, the resulting distribution of bone age predictions
yields a predictive $\mu(x)$ and $\sigma(x)$,
computed identically to Eq.~\eqref{eq:mcdbnn_meanstd}, from which the $\Gamma_{\delta}(x)$ is obtained identically to
Eq.~\eqref{eq:mcd_interval}.

\section{Experimental Setting and Results}\label{sec:results}
We evaluate the three backbone architectures and six UQ methods both quantitatively and qualitatively in terms of point prediction accuracy and PI quality.

\subsection{Dataset, Experimental Setup and Evaluation Metrics}
We use the 2017 RSNA Bone Age Challenge dataset~\cite{halabi2019rsna}, consisting of hand radiographs, patient sex, and bone age annotations. The dataset was released as part of the RSNA 2017 Pediatric Bone Age Machine Learning Challenge. As the official test labels are unavailable, the training set is partitioned into training (6,305), validation (3,153), and calibration (3,153) subsets using a stratified 50/25/25 split, while the official validation set (1,425 images) serves as the test set. Bone age targets are normalized to $[0,1]$ using the maximum training age.

We evaluate three ImageNet-pretrained backbones: EfficientNet-B3 ($M{=}300$), ViT-B/16 ($M{=}224$), and ConvNeXtV2-Tiny ($M{=}300$). All models are optimized with Adam (learning rate $10^{-4}$, batch size $32$, $50$ epochs). For the conformal methods, we set $k=100$ for kNN-CP, while RF-CP uses 200 trees with a minimum leaf size of 5. To ensure statistical robustness, each backbone–UQ method combination is trained over 10 independent random seeds, with each seed determining both the network initialization and the data split.

The performance of all methods is evaluated on the common test set at desired coverage levels of $90\%$, $95\%$, and $99\%$. We evaluate coverage using PI coverage probability (PICP) while interval efficiency is measured by PI normalized average width (PINAW)~\cite{5672788,5428779}, where lower values indicate sharper intervals. We also report the Coverage Width-based Criterion (CWC)~\cite{5672788}, which combines PICP and PINAW into a single metric by penalizing under-covered PIs ($\eta{=}50$). Point prediction performance is evaluated using Mean Absolute Error (MAE).

\subsection{Comparative Point Prediction Results}
Table~\ref{tab:mae_results} reports that EfficientNet-B3 and ConvNeXtV2-Tiny outperforms ViT-B/16 in point prediction task. However, applying CQR reduces the accuracy across all models. This drop in performance becomes much more severe when the target coverage is increased from $90\%$ to $99\%$. At the $99\%$ level, EfficientNet-B3 remains relatively stable, while the other models, especially ConvNeXtV2-Tiny, suffer a sharp decline in both accuracy and stability.

\begin{table}[t]
\caption{Test-set MAE for bone age estimation.}
\label{tab:mae_results}
\centering
\footnotesize
\setlength{\tabcolsep}{3pt}
\begin{tabular*}{\textwidth}{@{\extracolsep{\fill}}lcccc@{}}
\toprule
\textbf{Method} & \textbf{$\delta$} & \shortstack{\textbf{EfficientNet}\\\textbf{-B3}} & \textbf{ViT-B/16} & \shortstack{\textbf{ConvNeXtV2}\\\textbf{-Tiny}} \\
\midrule
Deterministic & -- & $7.52 \pm 0.11$ & $8.54 \pm 0.49$ & $7.59 \pm 0.15$ \\
\midrule
BNN & -- & $10.27 \pm 0.67$ & $11.02 \pm 0.65$ & $20.84 \pm 8.61$ \\
\midrule
MCD & -- & $7.58 \pm 0.11$ & $8.64 \pm 0.48$ & $9.66 \pm 0.69$ \\
\midrule
\multirow{3}{*}{CQR} & $90\%$ & $8.06 \pm 0.34$ & $9.24 \pm 0.21$ & $9.57 \pm 3.50$ \\
 & $95\%$ & $8.47 \pm 0.38$ & $10.46 \pm 1.64$ & $12.64 \pm 5.99$ \\
 & $99\%$ & $10.71 \pm 1.34$ & $15.76 \pm 3.22$ & $26.78 \pm 8.40$ \\
\bottomrule
\end{tabular*}
\end{table}
\subsection{Comparative UQ Results}\label{sec:cp_results}
Table~\ref{tab:uq_main_90} presents the evaluation metrics for all six methods across the three backbones. Among the evaluated techniques, MCD is the least effective method at every level. Its empirical coverage falls $7$--$11$ points below the desired target regardless of backbone. For instance, it achieves $79.4$--$83.3\%$ at $\delta{=}90\%$, $84.0$--$87.5\%$ at $\delta{=}95\%$, $89.8$--$92.2\%$ at $\delta{=}99\%$. Although it produces the narrowest intervals, with PINAW dropping $0.127$ for EfficientNet-B3, under-coverage is heavily penalized. As a result, its CWC scores reach up to $69.8\pm73.5$ for EfficientNet-B3 at $\delta{=}95\%$. On the other hand, BNN mostly covers all three targets and for all backbones. For example, its empirical coverage reaches $95.7$--$97.5\%$ at the $\delta{=}95\%$ target, and rises to $98.2$--$99.2\%$ at $\delta{=}99\%$. However, its intervals are $1.5$--$2\times$ wider than the conformal methods at matched coverage. Additionally, it has a high PICP standard deviation, going up to $\pm4.80$ for ConvNeXtV2-Tiny. This indicates that some seeds are still under-covering.
The three conformal variants track the desired target closely. As a direct result, they achieve the lowest CWC across nearly every backbone and coverage combination. RF-CP provides the best coverage-width trade-off at the $\delta{=}90\%$. Meanwhile, among the conformal methods, CP generates the narrowest intervals. kNN-CP is generally the least efficient of the three conformal variants, particularly at $\delta{=}99\%$. CQR also reaches near-desired coverage. However, it is the only calibrated method whose efficiency decreases sharply as target coverage increases. At $\delta{=}90\%$ and $\delta{=}95\%$, its PINAW and CWC metrics are comparable to the conformal baselines. In contrast, at $\delta{=}99\%$, its interval width roughly increases. For example, its width increases from $0.207$ to $0.749$ for ConvNeXtV2-Tiny, and from $0.190$ to $0.509$ for ViT-B/16. Consequently, this makes CQR the least efficient calibrated method at high coverage.
Across the different backbones, EfficientNet-B3 consistently gives the tightest intervals for nearly every method. Conversely, ConvNeXtV2-Tiny shows the widest and most variable intervals at the $\delta{=}99\%$ target.

\begin{figure}[t]
\centering
 \includegraphics[width=\textwidth]{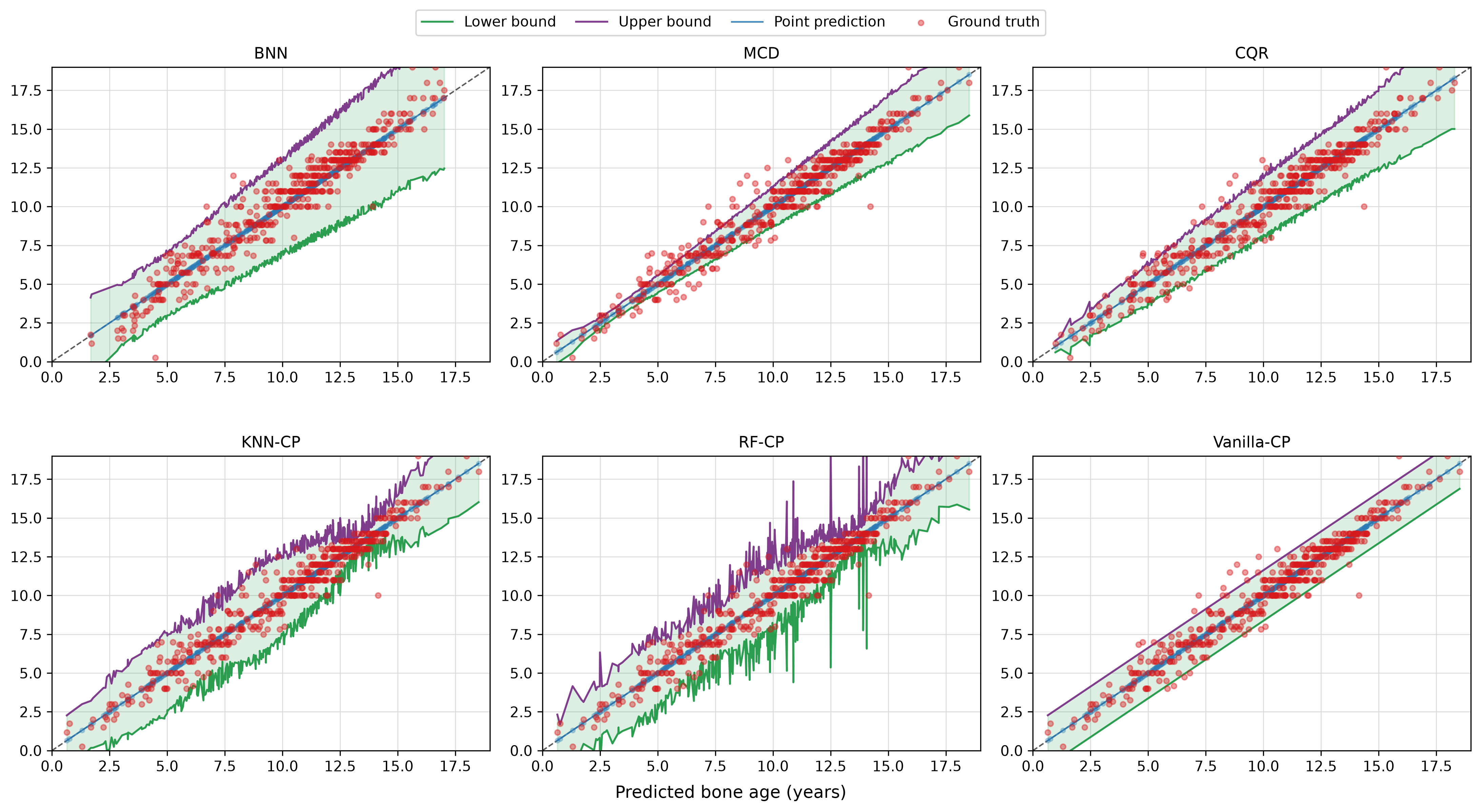}
\caption{PIs generated by the six UQ methods using the EfficientNet-B3 backbone at 95\% desired coverage. Test samples are ordered by increasing predicted bone age.}
\label{fig:supp_efficientnet_95_intervals}
\end{figure}

Figure~\ref{fig:supp_efficientnet_95_intervals} illustrates these trends qualitatively, showing the mean $95\%$ PIs generated by each of the six methods over 10 different random seeds on the same $500$ randomly selected test samples, using EfficientNet-B3 as a representative backbone. The narrow, closely-tracking bands produced by CP, kNN-CP, RF-CP, and CQR at this coverage level are visually consistent with their comparable PINAW and CWC scores, whereas BNN's bands are noticeably wider and more variable from sample to sample. MCD, in contrast, produces the visually tightest intervals of all six methods, yet its bands frequently fail to enclose the ground-truth value, offering a direct illustration of the systematic under-coverage reported above.

\begin{table} [htb]
\caption{UQ performance at 90\%, 95\%, and 99\% desired coverage (A: ConvNeXtV2-Tiny; B: EfficientNet-B3; C: ViT-B/16). \textbf{Bold} denotes the best-performing method for each backbone and coverage level.}
\label{tab:uq_main_90}
\centering
\footnotesize
\setlength{\tabcolsep}{4pt}
\resizebox{\textwidth}{!}{%
\begin{tabular}{clccccccccc}
\toprule
& & \multicolumn{3}{c}{$\delta=90\%$}
& \multicolumn{3}{c}{$\delta=95\%$}
& \multicolumn{3}{c}{$\delta=99\%$} \\
\cmidrule(lr){3-5}
\cmidrule(lr){6-8}
\cmidrule(lr){9-11}
 & \textbf{Method}
& \textbf{PICP (\%) $\rightarrow$} & \textbf{PINAW $\downarrow$} & \textbf{CWC $\downarrow$}
& \textbf{PICP (\%) $\rightarrow$} & \textbf{PINAW $\downarrow$} & \textbf{CWC $\downarrow$}
& \textbf{PICP (\%) $\rightarrow$} & \textbf{PINAW $\downarrow$} & \textbf{CWC $\downarrow$} \\
\midrule
\multirow{6}{*}{A}
& BNN
& $93.90 \pm 4.80$ & $0.510 \pm 0.079$ & $1.053 \pm 1.557$
& $96.20 \pm 3.10$ & $0.608 \pm 0.095$ & $1.309 \pm 1.208$
& $98.60 \pm 1.50$ & $0.799 \pm 0.124$ & $1.685 \pm 1.120$ \\
& MCD
& $81.30 \pm 0.02$ & $\bm{0.160 \pm 0.013}$ & $24.70 \pm 38.07$
& $86.10 \pm 0.02$ & $\bm{0.191 \pm 0.015}$ & $23.60 \pm 21.10$
& $91.10 \pm 0.01$ & $\bm{0.251 \pm 0.020}$ & $15.40 \pm 8.920$ \\
& Vanilla-CP
& $89.10 \pm 0.70$ & $0.169 \pm 0.008$ & $0.437 \pm 0.124$
& $94.40 \pm 0.60$ & $0.204 \pm 0.009$ & $0.452 \pm 0.145$
& $98.70 \pm 0.30$ & $0.288 \pm 0.012$ & $\bm{0.601 \pm 0.115}$ \\
& kNN-CP
& $89.20 \pm 0.80$ & $0.197 \pm 0.015$ & $0.448 \pm 0.186$
& $94.50 \pm 1.10$ & $0.260 \pm 0.025$ & $0.525 \pm 0.291$
& $\bm{99.00 \pm 0.30}$ & $0.482 \pm 0.078$ & $0.730 \pm 0.244$ \\
& RF-CP
& $\bm{90.30 \pm 0.90}$ & $0.224 \pm 0.022$ & $\bm{0.348 \pm 0.177}$
& $\bm{95.20 \pm 0.50}$ & $0.290 \pm 0.033$ & $\bm{0.413 \pm 0.161}$
& $\bm{99.00 \pm 0.30}$ & $0.476 \pm 0.070$ & $0.631 \pm 0.247$ \\
& CQR
& $89.60 \pm 0.40$ & $0.207 \pm 0.059$ & $0.443 \pm 0.161$
& $94.70 \pm 0.50$ & $0.308 \pm 0.103$ & $0.585 \pm 0.251$
& $98.80 \pm 0.20$ & $0.749 \pm 0.179$ & $1.476 \pm 0.569$ \\
\midrule
\multirow{6}{*}{B}
& BNN
& $95.60 \pm 2.30$ & $0.285 \pm 0.049$ & $\bm{0.285 \pm 0.049}$
& $97.50 \pm 1.40$ & $0.339 \pm 0.059$ & $\bm{0.339 \pm 0.059}$
& $99.20 \pm 0.70$ & $0.446 \pm 0.077$ & $0.598 \pm 0.196$ \\
& MCD
& $79.40 \pm 0.03$ & $\bm{0.127 \pm 0.012}$ & $51.30 \pm 62.30$
& $84.00 \pm 0.03$ & $\bm{0.151 \pm 0.014}$ & $69.80 \pm 73.50$
& $89.80 \pm 0.02$ & $\bm{0.199 \pm 0.019}$ & $27.40 \pm 22.84$ \\
& Vanilla-CP
& $89.40 \pm 0.60$ & $0.140 \pm 0.002$ & $0.312 \pm 0.100$
& $94.30 \pm 0.50$ & $0.174 \pm 0.003$ & $0.429 \pm 0.055$
& $98.80 \pm 0.20$ & $0.256 \pm 0.007$ & $\bm{0.517 \pm 0.091}$ \\
& kNN-CP
& $89.30 \pm 0.90$ & $0.161 \pm 0.005$ & $0.374 \pm 0.152$
& $94.70 \pm 0.60$ & $0.216 \pm 0.010$ & $0.429 \pm 0.154$
& $\bm{99.00 \pm 0.40}$ & $0.411 \pm 0.050$ & $0.680 \pm 0.242$ \\
& RF-CP
& $\bm{89.60 \pm 0.70}$ & $0.162 \pm 0.007$ & $0.325 \pm 0.113$
& $\bm{94.90 \pm 0.70}$ & $0.209 \pm 0.014$ & $0.353 \pm 0.152$
& $98.90 \pm 0.20$ & $0.337 \pm 0.030$ & $0.520 \pm 0.192$ \\
& CQR
& $89.30 \pm 0.80$ & $0.159 \pm 0.005$ & $0.390 \pm 0.103$
& $94.50 \pm 0.40$ & $0.211 \pm 0.012$ & $0.482 \pm 0.046$
& $98.70 \pm 0.20$ & $0.342 \pm 0.025$ & $0.710 \pm 0.138$ \\
\midrule
\multirow{6}{*}{C}
& BNN
& $93.00 \pm 3.70$ & $0.271 \pm 0.039$ & $0.605 \pm 1.037$
& $95.70 \pm 2.10$ & $0.323 \pm 0.047$ & $0.573 \pm 0.427$
& $98.20 \pm 0.90$ & $0.425 \pm 0.061$ & $0.993 \pm 0.292$ \\
& MCD
& $83.30 \pm 0.03$ & $0.163 \pm 0.012$ & $16.30 \pm 33.01$
& $87.50 \pm 0.03$ & $\bm{0.195 \pm 0.014}$ & $21.81 \pm 38.44$
& $92.20 \pm 0.02$ & $\bm{0.256 \pm 0.019}$ & $12.14 \pm 13.94$ \\
& Vanilla-CP
& $89.50 \pm 0.80$ & $\bm{0.160 \pm 0.008}$ & $0.343 \pm 0.153$
& $\bm{95.00 \pm 0.40}$ & $0.199 \pm 0.010$ & $0.315 \pm 0.123$
& $\bm{98.90 \pm 0.20}$ & $0.290 \pm 0.018$ & $0.504 \pm 0.139$ \\
& kNN-CP
& $89.70 \pm 0.70$ & $0.180 \pm 0.010$ & $0.313 \pm 0.152$
& $95.20 \pm 0.50$ & $0.246 \pm 0.018$ & $\bm{0.289 \pm 0.141}$
& $99.10 \pm 0.30$ & $0.494 \pm 0.091$ & $0.594 \pm 0.181$ \\
& RF-CP
& $\bm{90.10 \pm 0.60}$ & $0.195 \pm 0.011$ & $\bm{0.273 \pm 0.126}$
& $95.20 \pm 0.40$ & $0.254 \pm 0.015$ & $0.344 \pm 0.149$
& $99.20 \pm 0.20$ & $0.447 \pm 0.043$ & $\bm{0.485 \pm 0.102}$ \\
& CQR
& $89.90 \pm 0.80$ & $0.190 \pm 0.006$ & $0.340 \pm 0.131$
& $94.40 \pm 0.50$ & $0.252 \pm 0.025$ & $0.582 \pm 0.160$
& $98.90 \pm 0.30$ & $0.509 \pm 0.085$ & $0.852 \pm 0.300$ \\
\bottomrule
\end{tabular}%
}
\end{table}

\section{Conclusion}
\label{sec:conclusion}

This paper benchmarked various UQ methods across three backbones for bone age estimation on the RSNA Bone Age dataset. We offer a uniform comparison and practical guidance based on the coverage-width trade-off.

EfficientNet-B3 gave the strongest point-prediction accuracy, followed by ConvNeXtV2-Tiny and ViT-B/16. All CP methods achieved valid coverage: vanilla CP produced the narrowest intervals, kNN-CP and RF-CP traded modest width for adaptivity, and CQR matched CP at $90\%$ but grew wide and unstable at $99\%$. The sampling-based methods offered no such guarantee: MCD appeared efficient but consistently under-covered, reflected in a far higher CWC, while BNN over-covered at the cost of the widest, most variable intervals.

Our results identify RF-CP as the most effective UQ method, providing the best trade-off between coverage and interval width through adaptive PIs. Yet, this performance comes at the cost of training an additional RF model to estimate sample difficulty. kNN-CP also produces adaptive PIs but requires careful tuning $k$, while CQR requires training the predictor to estimate conditional quantiles. In contrast, Vanilla CP is simple, computationally inexpensive, and parameter-free, but produces constant-width PIs that cannot adapt to sample difficulty. Finally, MCD tends to underestimate uncertainty, whereas BNNs yield overly conservative intervals, indicating that both benefit from additional calibration. These trends are consistent across all three backbone architectures.

Although this benchmark focuses on pediatric hand radiographs, future work will investigate the generalizability of these findings across other medical imaging modalities and expand the comparison to emerging UQ methods.

\begin{credits}
\subsubsection{\ackname}This paper has been produced benefiting from the 2510 Program of The Scientific and Technological Research Council of Türkiye (project no: 124N419). The paper also benefited from Istanbul Technical University Scientific Research Projects (ITU BAP) funds, grant number 47653.

\subsubsection{\discintname}
The authors have no competing interests to declare that are
relevant to the content of this article.
\end{credits}

\newpage
\bibliographystyle{splncs04}
\bibliography{main}

@article{prokop2021,
author = {Prokop-Piotrkowska, Monika and Marszałek-Dziuba, Kamila and Moszczyńska, Elżbieta and Szalecki, Mieczysław and Jurkiewicz, Elżbieta},
year = {2021},
month = {08},
pages = {251-262},
title = {Traditional and New Methods of Bone Age Assessment-An Overview},
volume = {13},
journal = {Journal of Clinical Research in Pediatric Endocrinology}
}

@Article{diagnostics15030257,
AUTHOR = {Yuan, Wenhao and Fan, Pei and Zhang, Le and Pan, Wenbiao and Zhang, Liwei},
TITLE = {Bone Age Assessment Using Various Medical Imaging Techniques Enhanced by Artificial Intelligence},
JOURNAL = {Diagnostics},
VOLUME = {15},
YEAR = {2025},
NUMBER = {3},
ARTICLE-NUMBER = {257},
PubMedID = {39941187},
ISSN = {2075-4418}
}

@article{zhang2026,
author = {Zhang, Hengsheng and Wu, Jiancheng and Zhou, Lele and Li, Jigang},
year = {2026},
month = {05},
pages = {},
title = {Uncertainty-aware multi-stream deep learning for pediatric orthopedic bone age assessment from hand radiographs},
journal = {Journal of King Saud University Computer and Information Sciences}
}

@inproceedings{pediatric2018,
  title={Paediatric bone age assessment using deep convolutional neural networks},
  author={Iglovikov, Vladimir I and Rakhlin, Alexander and Kalinin, Alexandr A and Shvets, Alexey A},
  booktitle={International Workshop on Deep Learning in Medical Image Analysis},
  pages={300--308},
  year={2018},
  organization={Springer}
}

@article{yang2023multi,
  title={Multi-scale multi-reception attention network for bone age assessment in X-ray images},
  author={Yang, Zhichao and Cong, Cong and Pagnucco, Maurice and Song, Yang},
  journal={Neural Networks},
  volume={158},
  pages={249--257},
  year={2023},
  publisher={Elsevier}
}

@article{zhang2024bae,
  title={BAE-ViT: an efficient multimodal vision transformer for bone age estimation},
  author={Zhang, Jinnian and Chen, Weijie and Joshi, Tanmayee and Zhang, Xiaomin and Loh, Po-Ling and Jog, Varun and Bruce, Richard J and Garrett, John W and McMillan, Alan B},
  journal={Tomography},
  volume={10},
  number={12},
  pages={2058--2072},
  year={2024},
  publisher={MDPI}
}

@article{kim2024assessment,
  title={Assessment of bone age based on hand radiographs using regression-based multi-modal deep learning},
  author={Kim, Jeoung Kun and Park, Donghwi and Chang, Min Cheol},
  journal={Life},
  volume={14},
  number={6},
  pages={774},
  year={2024},
  publisher={MDPI}
}

@article{halabi2019rsna,
  title={The RSNA pediatric bone age machine learning challenge},
  author={Halabi, Safwan S and Prevedello, Luciano M and Kalpathy-Cramer, Jayashree and Mamonov, Artem B and Bilbily, Alexander and Cicero, Mark and Pan, Ian and Pereira, Lucas Ara{\'u}jo and Sousa, Rafael Teixeira and Abdala, Nitamar and others},
  journal={Radiology},
  volume={290},
  number={2},
  pages={498--503},
  year={2019},
  publisher={Radiological Society of North America}
}

@article{11360752,
  author={Msaddi, Saleh and Kumbasar, Tufan},
  journal={IEEE Transactions on Emerging Topics in Computational Intelligence}, 
  title={An Alliance for Uncertainty Quantification: Type-2 Fuzzy Logic Systems With Conformal Prediction}, 
  year={2026},
  volume={10},
  number={2},
  pages={2022-2032}
}

@article{Abdar,
  title={A review of uncertainty quantification in deep learning: Techniques, applications and challenges},
  author={Abdar, M and others},
  journal={Inf. Fusion.},
  volume={76},
  pages={243--297},
  year={2021},
  publisher={Elsevier}
}

@book{vovk2005algorithmic,
  title={Algorithmic learning in a random world},
  author={Vovk, Vladimir and Gammerman, Alexander and Shafer, Glenn},
  year={2005},
  publisher={Springer}
}

@inproceedings{papadopoulos2002inductive,
  title={Inductive confidence machines for regression},
  author={Papadopoulos, Harris and Proedrou, Kostas and Vovk, Volodya and Gammerman, Alex},
  booktitle={European conference on machine learning},
  pages={345--356},
  year={2002},
  organization={Springer}
}

@article{lei2018distribution,
  title={Distribution-free predictive inference for regression},
  author={Lei, Jing and G’Sell, Max and Rinaldo, Alessandro and Tibshirani, Ryan J and Wasserman, Larry},
  journal={Journal of the American Statistical Association},
  volume={113},
  number={523},
  pages={1094--1111},
  year={2018},
  publisher={Taylor \& Francis}
}

@inproceedings{papadopoulos2008normalized,
  title={Normalized nonconformity measures for regression conformal prediction},
  author={Papadopoulos, Harris and Gammerman, Alex and Vovk, Volodya},
  booktitle={Proceedings of the IASTED International Conference on Artificial Intelligence and Applications (AIA 2008)},
  pages={64--69},
  year={2008}
}

@article{papadopoulos2011regression,
  title={Regression conformal prediction with nearest neighbours},
  author={Papadopoulos, Harris and Vovk, Vladimir and Gammerman, Alex},
  journal={Journal of Artificial Intelligence Research},
  volume={40},
  pages={815--840},
  year={2011}
}

@article{johansson2014regression,
  title={Regression Conformal Prediction with Random Forests},
  author={Johansson, Ulf and Bostr{\"o}m, Henrik and L{\"o}fstr{\"o}m, Tuve and Linusson, Henrik},
  journal={Machine Learning},
  volume={97},
  pages={155--176},
  year={2014},
  publisher={Springer}
}

@article{bostrom2017accelerating,
  title={Accelerating Difficulty Estimation for Conformal Regression Forests},
  author={Bostr{\"o}m, Henrik and Linusson, Henrik and L{\"o}fstr{\"o}m, Tuve and Johansson, Ulf},
  journal={Annals of Mathematics and Artificial Intelligence},
  volume={81},
  pages={125--144},
  year={2017},
  publisher={Springer}
}

@inproceedings{romano2019conformalized,
  title={Conformalized Quantile Regression},
  author={Romano, Yaniv and Patterson, Evan and Cand{\`e}s, Emmanuel J.},
  booktitle={Advances in Neural Information Processing Systems},
  volume={32},
  year={2019}
}

@article{koenker1978regression,
  title={Regression Quantiles},
  author={Koenker, Roger and Bassett, Gilbert},
  journal={Econometrica},
  volume={46},
  number={1},
  pages={33--50},
  year={1978}
}

@article{huang2025torchcp,
  title={Torchcp: A python library for conformal prediction},
  author={Huang, Jianguo and Song, Jianqing and Zhou, Xuanning and Jing, Bingyi and Wei, Hongxin},
  journal={Journal of Machine Learning Research},
  volume={26},
  number={266},
  pages={1--25},
  year={2025}
}

@article{basora2025benchmark,
  title={A benchmark on uncertainty quantification for deep learning prognostics},
  author={Basora, Luis and Viens, Arthur and Chao, Manuel Arias and Olive, Xavier},
  journal={Reliability Engineering \& System Safety},
  volume={253},
  pages={110513},
  year={2025},
  publisher={Elsevier}
}

@article{bench2026systematic,
  title={A systematic evaluation of uncertainty quantification techniques in deep learning: a case study in photoplethysmography signal analysis},
  author={Bench, Ciaran and Pfeffer, Oskar and Desai, Vivek and Moulaeifard, Mohammad and Coquelin, Loic and Charlton, Peter H and Strodthoff, Nils and Hegemann, Nando and Aston, Philip J and Thompson, Andrew},
  journal={Machine Learning: Health},
  volume={2},
  number={1},
  pages={015011},
  year={2026},
  publisher={IOP Publishing}
}

@article{upalananda2026conformalized,
  title={Conformalized Deep Regression for Age Estimation from Panoramic Radiographs: An Uncertainty-Aware Approach},
  author={Upalananda, Witsarut and Chairat, Sawrawit and Prapayasatok, Sangsom and Nalampang, Sakarat and Chaichulee, Sitthichok},
  journal={Forensic Sciences},
  volume={6},
  number={2},
  pages={50},
  year={2026},
  publisher={MDPI}
}

@inproceedings{blundell2015weight,
  title={Weight uncertainty in neural network},
  author={Blundell, Charles and Cornebise, Julien and Kavukcuoglu, Koray and Wierstra, Daan},
  booktitle={International Conference on Machine Learning},
  pages={1613--1622},
  year={2015},
  organization={PMLR}
}

@inproceedings{gal2016dropout,
  title={Dropout as a Bayesian approximation: Representing model uncertainty in deep learning},
  author={Gal, Yarin and Ghahramani, Zoubin},
  booktitle={International Conference on Machine Learning},
  pages={1050--1059},
  year={2016},
  organization={PMLR}
}

@ARTICLE{5428779,
  author={Khosravi, Abbas and Nahavandi, Saeid and Creighton, Doug},
  journal={IEEE Transactions on Power Systems},
  title={Construction of Optimal Prediction Intervals for Load Forecasting Problems},
  year={2010},
  volume={25},
  number={3},
  pages={1496-1503}
}

@ARTICLE{5672788,
  author={Khosravi, Abbas and Nahavandi, Saeid and Creighton, Doug and Atiya, Amir F.},
  journal={IEEE Transactions on Neural Networks},
  title={Lower Upper Bound Estimation Method for Construction of Neural Network-Based Prediction Intervals},
  year={2011},
  volume={22},
  number={3},
  pages={337-346}
}

@inproceedings{sutha2025efficientnet,
  title={An Enhanced Approach for Bone-Age Assessment Using EfficientNet-B3 Architecture},
  author={Sutha, J and Dhanasekaran, S and Murugan, BS and Manjunath, TC},
  booktitle={2025 International Conference on Data Science and Business Systems (ICDSBS)},
  pages={1--6},
  year={2025},
  organization={IEEE}
}

@article{bram2025skeletal,
  title     = {Determination of Skeletal Age From Hand Radiographs Using Deep Learning},
  author    = {Bram, Joshua T. and Pareek, Ayoosh and Beber, Samuel A. and Jones, Ruth H. and Shariatnia, M. Moein and Daliliyazdi, Amir and Tracey, Olivia C. and Green, Daniel W. and Fabricant, Peter D.},
  journal   = {The American Journal of Sports Medicine},
  volume    = {53},
  number    = {11},
  pages     = {2715--2725},
  year      = {2025}
}

@software{krishnan2022bayesiantorch,
  author       = {Ranganath Krishnan and Pi Esposito and Mahesh Subedar},               
  title        = {Bayesian-Torch: Bayesian neural network layers for uncertainty estimation},
  month        = jan,
  year         = 2022,
}

\end{document}